\documentclass[aps,pra,superscriptaddress,twocolumn,longbibliography,floatfix,10pt]{revtex4-2}
\usepackage{units}
\usepackage{amsmath}
\usepackage{amsthm}
\usepackage{amssymb}
\usepackage{graphicx}
\usepackage[english]{babel}
\usepackage[utf8]{inputenc}
\usepackage{mathtools}
\usepackage{color}
\usepackage[dvipsnames]{xcolor}
\usepackage{bbold}
\usepackage{braket}
\usepackage{tabularray}
\usepackage[version=3]{mhchem}
\usepackage{dsfont}
\usepackage{ulem}
\newcommand{\redwavy}{%
  \bgroup
  \markoverwith{%
    \textcolor{red}{\lower3.5pt\hbox{\sixly\char58}}%
  }%
  \ULon
}

\usepackage{multirow}

\newcommand\piovertwo{\stackrel{\mathclap{\mbox{\small $\pi$/2}}}{\longrightarrow}}
\newcommand\delay{\stackrel{\mathclap{\mbox{\small delay}}}{\longrightarrow}}

\usepackage{graphicx}

\usepackage[pdfencoding=auto, psdextra]{hyperref}

\begin{document}

\title{Probing Rydberg-state energy shifts beyond the standard quantum limit \\ using a one-step entanglement protocol}

\author{Philip Kitson} 
\affiliation{Quantum Research Center, Technology Innovation Institute, P.O.\,Box 9639 Abu Dhabi, UAE}

\author{Ian Iucker}
\affiliation{Department of Biochemistry, Chemistry, and Physics, Georgia Southern University, Statesboro, GA 30460-8031, USA}

\author{Payton Hamilton} 
\affiliation{Department of Biochemistry, Chemistry, and Physics, Georgia Southern University, Statesboro, GA 30460-8031, USA}

\author{Luigi Amico} 
\affiliation{Quantum Research Center, Technology Innovation Institute, P.O.\,Box 9639 Abu Dhabi, UAE}
\affiliation{Dipartimento di Fisica e Astronomia ``Ettore Majorana'', Universit\'a di Catania, Via S.\,Sofia 64, 95123 Catania, Italy}
\affiliation{INFN-Sezione di Catania, Via S.\,Sofia 64, 95123 Catania, Italy}

\author{Gerhard Birkl} 
\affiliation{Technische Universit\"at Darmstadt, Institute f\"ur Angewandte Physik, Schlossgartenstra\ss e\,7, 64289 Darmstadt, Germany}
\affiliation{Helmholtz Forschungsakademie Hessen f\"ur FAIR (HFHF), GSI Helmholtzzentrum f\"ur Schwerionenforschung, 64291 Darmstadt, Germany}

\author{Mark Edwards}
\affiliation{Department of Biochemistry, Chemistry, and Physics, Georgia Southern University, Statesboro, GA 30460-8031, USA}

\author{Juan Polo}
\affiliation{Quantum Research Center, Technology Innovation Institute, P.O.\,Box 9639 Abu Dhabi, UAE}

\date{\today}

\begin{abstract}

We present a quantum-sensing protocol for measuring the energy shift of a Rydberg state in a neutral-atom array using entangled many-body states of $N$ two-level atoms. The protocol is based on a collective $N$-atom Rydberg facilitation scheme applied to a specific atom network in which the atoms are located at the vertices of an $N$-sided regular polygon. With such a configuration, we show that an entangled state of the GHZ type can be achieved through the application of a  single laser pulse of suitable duration and of equal strength at all sites of the polygon. The sensor, then, is accomplished by a Ramsey sequence of the GHZ state. This way, we can effectively sense externally applied phase shifts such as induced by the energy shift in electric, magnetic, or laser fields. We show that our protocol can achieve Heisenberg-limited sensitivity, scaling as $1/N$. 
\end{abstract}


\maketitle

\section{Introduction}
\label{introduction}



Quantum sensing is one of the principal pillars of quantum technology~\cite{degen_quantum_2017, kitching_atom-based_2025}. Its central goal is to exploit quantum effects such as coherence, squeezing, and entanglement to estimate physical parameters with a precision inaccessible to classical probes. For independent particles, statistical fluctuations generally constrain the uncertainty to the standard quantum limit $\propto N^{-1/2} $. Quantum correlations can mitigate the effects of measurement noise and, potentially, provide a scaling approaching the Heisenberg limit  $\propto N^{-1}$~\cite{ye_essay_2024}. 


Although the standard quantum limit has been surpassed experimentally in a few notable cases, including LIGO/VIRGO interferometers \cite{aasi2013enhanced} and optical clocks \cite{schulte2020prospects,pedrozo2020entanglement}, achieving a practical and reproducible quantum advantage remains extremely challenging. In particular, it is important to identify sensing platforms that combine quantum enhancement with microscopic control, scalability, high spatial resolution, and feasible experimental complexity. 

Restricting to electric or magnetic fields sensing, Rydberg atoms have a great potential in bringing  together these requirements. Their large polarizability and strong, tunable interactions make them highly sensitive probes of external fields~\cite{gallagher_rydberg_1988, adams_rydberg_2019, wu_concise_2021}, while their manipulation in vapors and in microscopic atomic arrays offers a route toward compact and spatially resolved quantum sensors~\cite{nill_avalanche_2024,kitson2026rydberg}. 
Indeed, relying on some of the features above, Rydberg-atoms have been demonstrated to be effective for the  detection of microwave fields on broadband~\cite{sedlacek2012microwave,sedlacek2013atom,meyer_assessment_2020,holloway2014broadband}. Based on an electromagnetic induced transparency detection of the atomic energy levels, a spatial resolution of hundreds of microns has been demonstrated in~\cite{holloway2014sub}, and modulated microwave signals have been detected by a similar logic~\cite{anderson2020atomic,jing2020atomic} - see~\cite{simons2021rydberg,zhang2024rydberg} for reviews. Squeezing and atom-atom interaction-generated quantum correlations may enable sub-standard-quantum-limit Rydberg sensing~\cite{eckner2023realizing,kurzyna2026microwave,wu2023quantum}, although demonstrating a metrological advantage in specific protocols remains a major challenge. 

\begin{figure}[ht]
    \centering
    \includegraphics[width=0.95\linewidth]{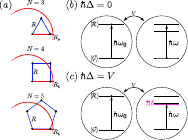}
    \caption{(a) Atomic configurations for $N = 3, 4$ and $5$ atoms, in which the nearest neighbor atoms are separated by $R$ and are located within a blockade radius $R_{b}$. (b) Two atom Rydberg blockade. Each atom is driven between $\ket{G} \to \ket{\mathcal{R}}$ with a bare transition energy $\hbar\omega_{0} = E_{\mathcal{R}} - E_{\mathcal{G}}$, but due to the Van der Waal interaction $V$ the Rydberg state is shifted forbidding simultaneous excitation. (c) Two atom Rydberg facilitation with additional shift. With a suitable detuning $\Delta$ the driving frequency $\hbar\omega = E_{\mathcal{R}} - E_{\mathcal{G}} - \hbar\Delta$ matches the transition energy allowing both atoms to be excited. External influences, such as electric or magnetic fields, can further shift the Rydberg state away from resonance by $\delta$.}
    \label{fig:poly_ramsey_blockade_facilitation}
\end{figure}

Here, we propose a sensing protocol for electromagnetic fields based on $N$ trapped Rydberg atoms localized in a two-dimensional array~\cite{comparat2010dipole,valado2016experimental,leonhardt2014switching,gutierrez2017experimental}. In our scheme, the Rydberg atoms are positioned at the vertices of a regular $N$-sided polygon as shown in Fig.~\ref{fig:poly_ramsey_blockade_facilitation}(a). By exploiting collective Rydberg facilitation in such a configuration~\cite{fu2023one}, a multipartite entangled state is generated by a single laser pulse (see Refs.~\cite{omran_generation_2019, li_adiabatic_2019, jin_preparing_2025} for alternative routes to generate entangled states in Rydberg networks). We then follow a Ramsey scheme to probe the shifts of the highly excited Rydberg energy levels induced by the interaction with external fields. To assess the performance advantage of this protocol, the sensitivity of interacting and non-interacting atomic ensembles are compared. 

The paper is organized as follows. In Sec.~\ref{model}, we introduce the Hamiltonian and the equations of motion describing the dynamics of Rydberg excitations. 
Section~\ref{sec:methods} describes the sensing protocol, where we show how the effective $\pi/2$-pulse produces a GHZ state and how this state accumulates a phase introduced by the Rydberg energy shift. In Sec.~\ref{sec:results}, we show the full interferometric sequence and provide specific examples with experimentally realistic parameters. The sensitivity for different $N$-atom systems, showing Heisenberg scaling proportional to $1/N$ is also presented. Finally, Sec.~\ref{conclusions} summarizes our conclusions. Additional details of the calculations are provided in the appendices.

 

\section{Model}
\label{model}



We study an ensemble of $N$ Rydberg atoms interacting through dipolar interactions and arranged at the vertices of a regular polygon. The polygon radius is chosen such that the nearest neighbor separation $R$ is smaller than the Rydberg blockade radius such that $R < R_{b}$ - see Fig.~\ref{fig:poly_ramsey_blockade_facilitation}(a). Each atom is described as an effective two-level system with ground state $|\mathcal{G}\rangle\equiv|0\rangle$ and Rydberg state $|\mathcal{R}\rangle\equiv|1\rangle$. 

The system can be modeled with the $N$-atom Hamiltonian~\cite{adams_rydberg_2019, browaeys_many-body_2020}
\begin{equation}
\hat{H}_{N}
=
\tfrac{1}{2}\hbar\Omega
\sum_{i=1}^{N}
\hat{\sigma}_{i}^{x} - 
\hbar\Delta
\sum_{i=1}^{N}\hat{n}_{i} + 
\sum_{i\ne j}^{N}V_{ij}\hat{n}_{i}\hat{n}_{j}
\label{gen_H2}
\end{equation}
where $\hat{\sigma}_{i}^{x}=|0\rangle_{i}\langle 1|+|1\rangle_{i}\langle 0|$  flips the state of atom $i$ and $\hat{n}_{i}=|1\rangle_{i}\langle 1|$ measures its excitation state. 
The parameter $\Delta$ is the detuning from resonance of the laser coupling the ground and Rydberg states and $\Omega$ is the Rabi frequency of the laser coupling. The dipolar interaction energy between atoms $i$ and $j$, $V_{ij}$, is modeled as an isotropic Van der Waals coupling so that 
\begin{equation}
V_{ij} = \frac{C_{6}}{|{\bf R}_{i}-{\bf R}_{j}|^{6}}
\end{equation}
where ${\bf R}_{i}$ and ${\bf R}_{j}$ are the position vectors of atoms $i$ and $j$. The parameter $C_{6}$ measures the coupling strength of the electric dipole moments between atoms. We note that the dipolar term in $\hat{H}$ is non-zero only if $n_{i}=n_{j}=1$.


A set of basis states for the general $N$-atom Hamiltonian are $|n_{1}\dots n_{N}\rangle$ where the $n_{i}\in\{0,1\}$ for $i=1,\dots N$. 
We take the collective ground state (GS) as the first state up to the fully excited state (FES).

Thus, to get the general equations of motion we write the state vector as
\begin{eqnarray}
|\psi(t)\rangle 
&=& 
\sum_{n_{1}\dots n_{N}=00\dots 0}^{11\dots 1}
\tilde{c}_{n_{1}\dots n_{N}}
e^{-i\left(\sum_{i=1}^{N}(E_{n_{i}}+n_{i}\hbar\Delta)\right)t/\hbar}\nonumber\\
&\times&
|n_{1}\dots n_{N}\rangle.
\end{eqnarray}
Inserting this form of the state vector into the time-dependent Schr\"odinger equation using the Hamiltonian of Eq.\,(\ref{gen_H2}) results in the following equations of motion
\begin{eqnarray}
i\dot{\tilde{c}}_{n_{1}\dots n_{N}}
&=&
-\left(\sum_{i=1}^{N}n_{i}\right)\Delta
\tilde{c}_{n_{1}\dots n_{N}} +
\tfrac{1}{2}\Omega
\sum_{i=1}^{N}\tilde{c}_{n_{1}\dots\bar{n}_{i}\dots n_{N}}\nonumber\\
&+&
\left(
\sum_{i=1}^{N-1}\sum_{j=i+1}^{N}
\left(
\frac{(C_{6}/\hbar)n_{i}n_{j}}{|{\bf R}_{i}-{\bf R}_{j}|^{6}}
\right)
\right)\tilde{c}_{n_{1}\dots n_{N}}
\label{final_eoms}
\end{eqnarray}
where, in the term proportional to $\Omega$, $\bar{n}_{i}$ denotes the occupation obtained by flipping the state of atom $i$. Thus, $\tilde{c}_{n_{1}\dots \bar{n}_{i}\dots n_{N}}$ is the amplitude of the basis state that differs from $\ket{n_{1}\dots n_{i}\dots n_{N}}$ only in the state of atom $i$.



    \label{fig:blockade_faciliation_N_2}

One well-known phenomenon exhibited by an array of laser-driven Rydberg atoms is the Rydberg blockade\,\cite{jaksch_fast_2000,lukin_dipole_2001}. In the minimum configuration, where two closely spaced atoms are subjected to a laser pulse designed to excite a single atom to the Rydberg state, excitation of both atoms is suppressed. This is depicted schematically in Fig.~\ref{fig:poly_ramsey_blockade_facilitation}(b). The Rydberg blockade occurs because the strong dipolar interaction of the pair of atoms, when they are both excited, shifts the Rydberg-state energies out of resonance with the laser pulse. 
%
Dramatically different behavior occurs when the laser detuning is adjusted to compensate for the dipolar interaction shift (Fig.~\ref{fig:poly_ramsey_blockade_facilitation} (c)). 
Under this condition, the interaction brings the excitation of a second atom into resonance, enabling population transfer from the 
GS to the 
FES. This interaction-assisted excitation process is known as the Rydberg anti-blockade or facilitation.




\section{Ramsey protocol for N-entangled atoms}
\label{sec:methods}

\subsection{N-atom facilitation}
\label{sec:Natomfacilitation}

 We consider a system of $N$ two-level atoms located at the vertices  of an $N$-sided regular polygon. By suitably choosing the laser detuning, the interaction energy of the FES compensates for the energy mismatch associated with the collective excitation, bringing the GS and the FES into resonance.

In particular, this can be accomplished by the so called Rydberg facilitation, meaning 
$\Delta=\Delta_{0}$, so that $N\hbar\Delta_{0}$ is equal to the dipolar interaction energy present when all of the atoms are excited to the Rydberg state. That is
\begin{equation}
N\hbar\Delta_{0} = 
\sum_{i=1}^{N-1}\sum_{j=i+1}^{N}
\left(
\frac{C_{6}}{|{\bf R}_{i}-{\bf R}_{j}|^{6}}
\right)
\label{facilitation_detuning}
\end{equation}
where the sum runs over all pairs of the $N$ atoms and each pair is counted only once. 
A key benefit of locating the atoms at the vertices of a regular polygon is that the $N$-atom facilitation can be induced with a \textit{single laser detuning} acting on the whole ensemble of atoms. As a result of the system of this geometry this ensures that all atoms experience an identical local environment (see Tab.~\ref{tab:interaction_per_atom}).


\begin{table}[htb]
\centering
\setlength{\tabcolsep}{2.0pt}
\begin{tabular}{c|cccc}
\hline
$N$ & $3$ & $4$ & $5$ & $6$\\
\hline
$\overline{V}$ & $2V$ & $2.13V$ & $2.11V$ & $2.09V$ \\
$\Delta_0$ & $V$ & $\frac{17}{16}V$ & $V$ & $\frac{3611}{3456}V$\\[2pt]
\hline
\end{tabular}
\caption{The average interaction, $\overline{V}$, each atom experiences and the facilitation detuning, $\Delta_{0}$ for $N$ atom system.}

\label{tab:interaction_per_atom}
\end{table}

In particular, the dynamics connecting the different Rydberg-state configurations can be fully described in a reduced subspace by exploiting the rotational and reflection symmetries and restrict the Hamiltonian to the corresponding symmetry sector (see Appendix \ref{app:reduced_hamiltonian}). The reduced subspace is organized according to the number of Rydberg excitations, while retaining the distinct spatial arrangements of those excitations whenever they are not related by symmetry. Therefore, the resulting reduced Hamiltonian can be written as

\begin{eqnarray}
    H_{\mathrm{red}}
=
\hbar\Delta \textbf{D}
+ \tfrac{1}{2}\hbar\Omega\textbf{Q}.
\label{eq.red_hamilitonian}
\end{eqnarray}
Here, the diagonal elements of $\textbf{D}$ are then determined by the interaction energy of each configuration sector, whereas the elements of $\textbf{Q}$ follow from the number of single-atom transitions connecting the different sectors. The general construction is presented in Appendix~\ref{app:reduced_hamiltonian}, while the $N=4$ case, illustrating the underlying symmetries and the reduction from $16$ to six equations, is detailed in Appendices~\ref{sec:app_4atoms} and~\ref{sec:four_atom_facilitation}. 

Within the facilitation regime, an appropriate ratio between the facilitation detuning, $\Delta_{0}$, and the Rabi frequency, $\Omega$, enables the dynamics to be effectively described in terms of 
the GS and FES. The effective two-level dynamics can be understood from the resonance conditions of the many-body states. In the facilitation regime, the collective ground and fully excited Rydberg states are resonantly coupled, while the intermediate excitation manifolds are off-resonant and therefore only weakly populated. The dynamics can thus be approximated by an effective two-level system, with the intermediate states acting as virtual states that mediate the coupling between the ground and fully excited states. Our analysis shows that the ratio $\Delta/\Omega$, controls the energetic separation between the intermediate states and the GS and the FES manifold. This ratio is explored in Appendix~\ref{sec:parameter_selection_appendix}.

\begin{figure*}[ht]
    \centering
    \includegraphics[width=0.32\linewidth]{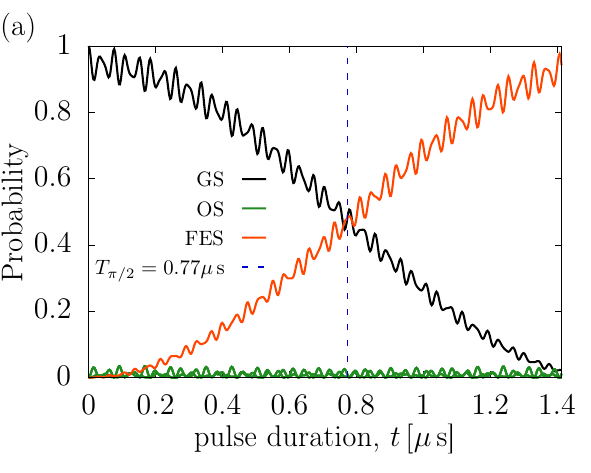}
    \includegraphics[width=0.32\linewidth]{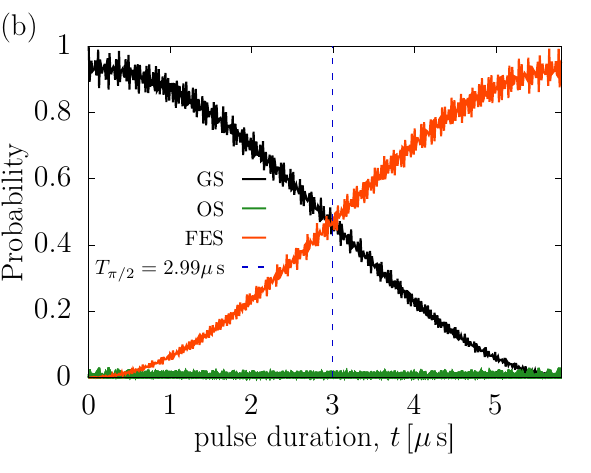}
    \includegraphics[width=0.32\linewidth]{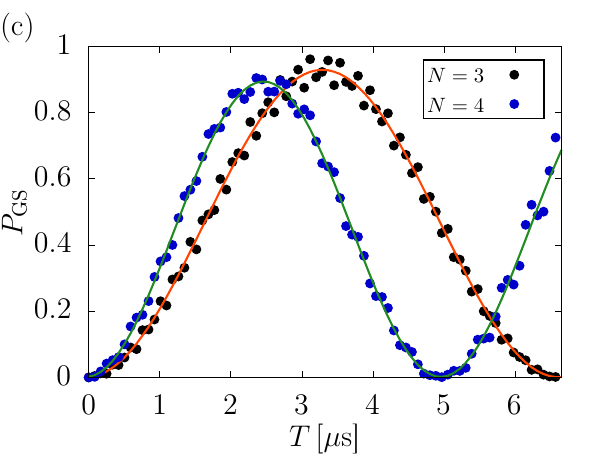}
    \caption{GHZ state preparation and use in a Ramsey sequence. The time evolution of the ground state GS (black), fully excited state FES (red) and other states OS (green) for (a) $N = 3$ (b) $N = 4$ atom ensembles. The dashed vertical line indicates the pulse duration at which the GS and FES are equal, corresponding to the $\pi/2$-pulse for a Ramsey sequence. (c) The ground state probability after the Ramsey sequence after a varying free evolution time $T$, for $N = 3$ and $N = 4$ atoms. The solution to the equations of motion (points) and a fit (curve) provided by Eq.~\eqref{eq:ground_state_prob_after_ramsey}. During the free evolution the system is exposed to an external shift corresponding to $\delta/(2\pi) = 0.05$ MHz. Parameters: $R = 10 \mu$m. }
    \label{fig:rabi_plus_ramsey_delta_only_free_evolution}
\end{figure*}

\subsection{Ramsey sequence}
\label{ramsey}

We design a Ramsey sequence that exploits the collective $N$-atom  Rydberg facilitation mechanism described in the previous section to  enhance the sensitivity of Rydberg energy-shift measurements. The first step of our protocol consists in preparing an $N$-atom GHZ state by suitably choosing the laser pulse duration, such that the system is brought into an approximately equal coherent superposition of the collective GS and FES. This collective excitation pulse constitutes the effective $\pi/2$ pulse of the Ramsey sequence (see Fig.~\ref{fig:rabi_plus_ramsey_delta_only_free_evolution}(a) and (b)). The full Ramsey sequence then consists of two effective $\pi/2$ pulses separated by a free-evolution time $T$, referred to as the interrogation time. During this free evolution, a relative phase accumulates between the GS and FES. The second $\pi/2$ pulse converts the accumulated phase into a measurable change in the GS population.
The preparation of GHZ states in Rydberg atom arrays has been extensively investigated through different approaches, including sequences of two-qubit entangling gates~\cite{graham2022multiqubit}, collective Rydberg blockade combined with global rotations and optimized pulses~\cite{cao2024multiqubit}, and controlled laser detuning and local light shifts to generate antiferromagnetic GHZ-like states~\cite{omran_generation_2019} (see Refs.~\cite{pogorelov2021compact} and \cite{bao2024creating} for the preparation of GHZ states with trapped ions and superconducting qubits, respectively). In contrast, our approach enables GHZ-state preparation using a single facilitation detuning in a regular polygon configuration. By choosing the duration $T_{\pi/2}$ of the laser pulse near the crossing point of the ground and fully excited state populations, $P_{\mathrm{GS}}$ and $P_{\mathrm{FES}}$, respectively, an effective $\pi/2$ pulse can be realized. Within the facilitation regime, the dynamics can be approximated as an effective coherent coupling between the collective ground state, $\ket{0}^{\otimes N}$, and the fully excited state, $\ket{1}^{\otimes N}$. When these states reach equal populations, the system is approximately in a GHZ state
\begin{equation}
\ket{\mathrm{GHZ}_N}
=
\frac{1}{\sqrt{2}}
\left(
\ket{0}^{\otimes N}
+
\ket{1}^{\otimes N}
\right),
\label{eq:ghz_state}
\end{equation}
forming the initial state for the Ramsey interrogation.

The duration of the $\pi/2$ pulse is determined by the collective population dynamics rather than by the single-atom Rabi frequency alone as discussed in Sec.~\ref{sec:ghz_prep_effective_dynamics_and_bounds}. In particular, the effective oscillation between the GS and FES depends on the number of atoms, $N$, the Rabi frequency, $\Omega$, and the facilitation detuning, $\Delta_{0}$ .This dependencies reflect the role of the virtual intermediate excitations that mediate the transition from $\ket{0}^{\otimes N}$ to $\ket{1}^{\otimes N}$  (see Appendix~\ref{app:effective_coupling}), therefore, by adiabatically eliminating the intermediate states, the time of the $\pi/2$-pulse can be estimated by,  

\begin{eqnarray}
    T_{\pi/2} = \frac{2^{N-2}\pi}{A_{N}N^{N/2}} \times\frac{\Delta_{0}^{N-1}}{\Omega^{N}}
    \overset{N>2}{\approx} \frac{2^{N-2}\pi}{A_{N}N^{N/2}} \times\frac{V^{N}}{\Omega^{N}}\frac{1}{V}
    \label{eq.period}
\end{eqnarray}
where $A_N$ is a dimensionless coefficient determined entirely by the polygon geometry and $V\equiv C_6/R^6$. 
The corresponding $T_{\pi/2}$, together with suitable ratios of the interaction strength, detuning, and Rabi frequency, ensures that the population of the intermediate excitation manifolds remains strongly suppressed. 


For small energy shifts, $\delta = \Delta - \Delta_0$, where the effective two-level system formed by the GS and FES dominate the dynamics, after the Ramsey sequence the probability of the GS, $P_{\mathrm{GS}}(T)$, is given by (see Appendix~\ref{app:effective_coupling}), 
\begin{equation}
P_{\mathrm{GS}}(T) = \sin^{2}\left(\tfrac{1}{2}N\delta T + \phi\right).
\label{eq:ground_state_prob_after_ramsey}
\end{equation}
Therefore, by measuring the ground-state probability after the Ramsey sequence for different delay times, $T$, we can fit with the functional form of Eq.~\eqref{eq:ground_state_prob_after_ramsey} to estimate
the Rydberg-state energy shift, $\delta$, and the phase offset, $\phi$. The resulting relation between the measured Ramsey signal and $\delta$ can then be used to determine the energy shift associated with a given experimental perturbation.

For non-interacting atoms, the ground state probability evolves as $\propto \sin^{2}(\delta T)$. Crucially, Eq.~\eqref{eq.period} shows that, because of entanglement, the phase accumulated during the free-evolution period is enhanced by a factor of $N$. For the $N$-atom GHZ state, the two components of the superposition differ in energy by $N\delta$, such that the relative phase evolves as $N\delta T$, rather than $\delta T$ for a single atom. Consequently, the Ramsey fringes oscillate $N$ times faster as a function of the unknown energy shift. This collective phase amplification is the origin of the quantum enhancement in the proposed sensing protocol and, under the measurement conditions considered below, leads to the \textit{Heisenberg scaling of the energy-shift sensitivity} with atom number.




\subsection{Sensitivity}
\label{sec:sensitivty}
The ground-state probability obtained after the Ramsey sequence, Eq.~\eqref{eq:ground_state_prob_after_ramsey}, is used as input to a Bayesian analysis to estimate the population uncertainty, $\sigma_P$, which is converted into an uncertainty in the free-evolution time, $\sigma_T$ (see Appendix~\ref{sec.bayesian_N_1} for an example of the Bayesian analysis). For interacting Rydberg atoms, the Bayesian analysis is performed using a fixed number of measurements, $n_m$, while varying the system size $N$. 

For non-interacting atoms, each atom constitutes an independent probe, such that the effective number of independent measurements is $Nn_m$. The uncertainty in $T$ can be related to the uncertainty in the detuning, $\delta$, through linear error propagation. Evaluating this relation at the time $T_{\star}$ corresponding to the first maximum gradient of the ground-state probability gives (see Appendix~\ref{sec.linear_err_prop})
\begin{equation}
\sigma_{\delta}
=
\frac{\sigma_P}
{\left|\partial P_{\mathrm{GS}}/\partial\delta\right|_{T=T_\star}}
=
\frac{|\delta|}{T_\star}\sigma_{T_\star}.
\end{equation}
Since $T_\star$ depends on the system size $N$, different Rydberg atoms configurations are evaluated at different interrogation times. To compare their detuning resolution, we introduce the reference time $T_{\mathrm{ref}}=T_\star(N=1)$ and define the reference-time normalized sensitivity as
\begin{equation}
S_{\delta}(N)
=
\sigma_\delta(N)\frac{T_\star(N)}{T_{\mathrm{ref}}}
=
\frac{|\delta|}{T_{\mathrm{ref}}}\sigma_{T_\star}(N).
\label{eq.sens_main_txt}
\end{equation}
This normalization removes the explicit dependence on the interrogation time, allowing us to compare the collective phase enhancement across different system sizes, which arises from the $N$-fold increase in the slope of the Ramsey oscillations.


\section{Results}
\label{sec:results}


Based on the concept shown in Fig.~\ref{fig:poly_ramsey_blockade_facilitation} (a), we propose an experimental implementation using a typical 2D network of Rydberg atoms positioned on the vertices of regular polygons by respectively positioned optical tweezers. The core tweezer array has equal spacing $R$, with atoms occupying selected sites to form the required pattern. The number of contributing sites can be easily scaled and parallelized operation of multiple polygons is possible as long as the separation of the individual polygons is surpassing the radius of Rydberg interaction.
Simultaneous excitation of all atoms is achieved by two-photon Rabi oscillation with light fields covering the size of the polygon. Centering the light field at the center of the polygon gives equal Rabi frequency for all atoms. The energy shift $V$ can be mapped spectroscopically and the detuning $\Delta$ can be selected by changing the energy of the sum of the energies of the two-photon excitation process. The  state of each atom can be determined by established techniques. Extension of the two-photon excitation to a Ramsey sequence has been demonstrated. Potential test fields for external interactions include magnetic fields~\cite{schaffner_quantum_2024}, static electric fields~\cite{ravets_coherent_2014,kitson2026rydberg}, microwave fields \cite{zhang:2026:v5nm-xwp5}, or laser fields \cite{Sylvain:2018:PhysRevLett.119.053202}.

To complement this description we provide the simulations with realistic parameters to demonstrate the experimental viability of the protocol, based on $^{87}$Rb Rydberg atom experiments. Rydberg states of $n >90$, have been experimentally reached~\cite{mohapatra2007coherent, baburajsheela2025observation, glick2026low}, we select $n = 95$, which offers a large Van der Waals interaction that in turn provides a large blockade radius $R_{b} = |C_{6}/\Omega|^{1/6}$.
Multiple atoms are excited to this state via a laser with a Rabi frequency $\Omega/(2\pi) = 6$ MHz, at which the interaction between the excited states is characterized by a Van der Waals coefficient
$C_{6}/(2\pi) = -30964$ GHz$\mu$m$^{6}$ (these parameters were obtained using the Alkali Rydberg Calculator (ARC)~\cite{sibalic_arc_2017}). Given these parameters, the blockade radius, is found to be $R_{b} = 13.2 \mu$m.

\subsection{GHZ-state preparation: A single-detuning protocol}
\label{sec:ghz_prep_effective_dynamics_and_bounds}




In this section we present the GHZ states preparation using the single facilitation detuning $\Delta_0$. With the atoms at the vertices of a regular polygon, the GS and the FES become effectively resonant (see Sec.~\ref{sec:Natomfacilitation}), enabling the dynamical preparation of a GHZ state at time $T_{\pi/2}$, as defined in Eq.~(\ref{eq.period}). The characteristic timescales associated with the $\pi/2$ pulse and the delay time $T$, for different numbers of Rydberg atoms $N$, are summarized in Tab.~\ref{tab:timing_of_rabi_and_ramsey}.

\begin{table}[htb]
\centering
\setlength{\tabcolsep}{2.0pt}
\begin{tabular}{cccccc}
\hline
$N$ & $R \, (\mu$m) & $\delta/(2\pi)$ (MHz) & $T_{\pi/2}$ ($\mu$s) &
$T_{\mathrm{opt}}$ ($\mu$s) & $T_{\mathrm{total}}$ ($\mu$s)\\
\hline
1 & --- & 0.1  & 0.412 & 2.5 & 3.324 \\
2 & 8 & 0.1 & 0.413  & 1.25  & 2.076\\
3 & 9.3 & 0.1 & 1.818 & 0.84 & 4.476 \\
4 & 10 & 0.1 & 2.99 & 0.63 & 6.61 \\
5 & 10.1 & 0.1 & 7.64 & 0.5 & 15.78 \\
6 & 10.3 & 0.1 & 11.43 & 0.42 & 23.28 \\
\hline
\end{tabular}
\caption{Time metrics for systems of $N$ atoms. Given the parameters of the nearest-neighbor atom separation $R$ and applied detuning $\delta$, the reported durations of the $\pi/2$ pulse and the optimal time, $T_{\mathrm{opt}}$, corresponding to quarter the period of $P_{\mathrm{GS}}$ - Ramsey oscillation period.}
\label{tab:timing_of_rabi_and_ramsey}
\end{table}

As show in Tab.~\ref{tab:timing_of_rabi_and_ramsey}, we optimize the distance between atoms to realize a GHZ-state within experimental time scales. This optimization however, leads to a small population of intermediate virtual states (see Sec.~\ref{ramsey}), which depends on the number of atoms $N$ and the ratio $\Omega/V$ (see Appendix~\ref{sec:parameter_selection_appendix}). In our protocol, we assume that the energy shift $\delta$ is absent during the $\pi/2$ pulse, which can be achieved when this shift is induced by a controllable external magnetic or electric field. If $\delta$ remains present throughout the entire sequence, it introduces an additional effective detuning between the GS and FES. In this case, the parameters $R$ and $C_6$ must be appropriately optimized to compensate for this effect (see Appendix~\ref{sec:delta_in_pi_pulse}).
Additionally, one can consider the robustness of the protocol to errors in the duration of the $\pi/2$ pulse. Such errors lead to an imbalance between the GS and FES populations, resulting in a reduction of the Ramsey fringe visibility described by Eq.~(\ref{eq:ground_state_prob_after_ramsey}) (see more details in Appendix~\ref{sec.errors}. Nevertheless, since these two states still dominate the dynamics, the enhanced sensitivity associated with the collective many-body phase accumulation is preserved.

\begin{figure}[ht]
    \centering
    \includegraphics[width=\linewidth]{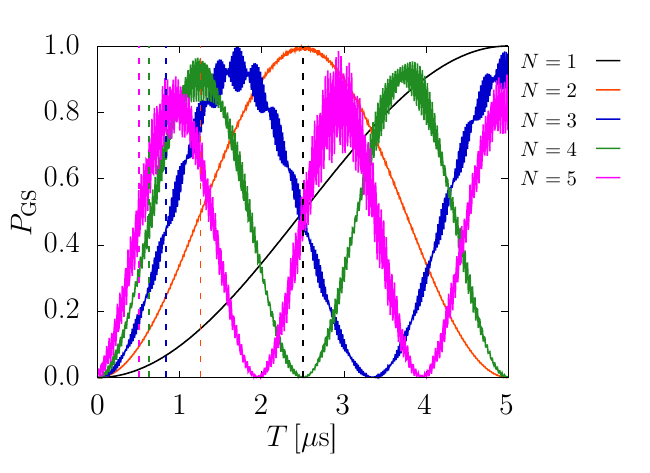}
    \caption{Ground-state probability, $P_{GS}$, after a Ramsey sequence as a function of the free evolution time $T$. The curves represent different number of atoms $N$, with the dashed vertical lines of corresponding color indicating the quarter period $T_{\mathrm{opt}}$. Parameters: $\delta / (2\pi) = 0.1$ MHz with the atom separation and corresponding $T_{\pi/2}$ shown in Tab.~\ref{tab:timing_of_rabi_and_ramsey}.}
    \label{fig:ramsey_all_N}
\end{figure}




\subsection{Ramsey interferometry, Heisenberg scaling and sensitivity}
\label{sensitivity}



In this section, we investigate the Ramsey interferometric protocol, where the $N$-fold enhancement in phase accumulation provided by the GHZ-like state leads to faster oscillations of the ground-state probability $P_{\mathrm{GS}}$. We characterize the resulting interferometric response to the perturbative detuning and its implications for the sensitivity of the protocol.

Figure~\ref{fig:rabi_plus_ramsey_delta_only_free_evolution}(c) shows the ground-state probability $P_{\mathrm{GS}}$ as a function of the free-evolution time $T$ for $N=3$ and $N=4$ atoms. The oscillation frequency increases with $N$, consistent with the expected scaling proportional to $N\delta$. Fitting the results to Eq.~\eqref{eq:ground_state_prob_after_ramsey} yields $\delta_{\mathrm{fit}} \approx 0.05 \times 10^{-3}\,$MHz, with phase offsets $\phi_{\mathrm{fit}}(N=3)\approx 0.019$ and $\phi_{\mathrm{fit}}(N=4)\approx 0.023$. The fitted value $\delta_{\mathrm{fit}}$ is used as a reference for the linear-response sensitivity analysis described above, while the estimation of $\delta$ itself is performed using Bayesian inference.

The dependence of the oscillation frequency on $N$ is further illustrated in Fig.~\ref{fig:ramsey_all_N} for $N\in\{1,\dots,5\}$ at fixed separations and $\delta$ corresponding to the values found in Tab.~\ref{tab:timing_of_rabi_and_ramsey}. The table also reports reports the Ramsey oscillation period $T_{\mathrm{R}}$ of the ground-state probability $P_{\mathrm{GS}}(T)$, which decreases approximately as $1/N$ for $N\in\{2,\dots,5\}$ at fixed $\delta$. 
We note that, for realistic experimental parameters, the $\pi/2$ pulse does not produce an ideal GHZ state, as residual population in intermediate states remains, which prevents complete population transfer between the GS and FES. This residual population also gives rise to fast oscillations superimposed on the main oscillation envelope. As discussed earlier, the preparation fidelity can be improved by appropriately adjusting the ratio $\Omega/V$, at the expense of longer preparation times.

With the Ramsey oscillations being characterized, we can now investigate the sensitivity of the protocol to the energy shift $\delta$. The sensitivity is evaluated at the interrogation time $T_\star$, corresponding to the maximum gradient of $P_{\mathrm{GS}}(T)$, which occurs near $T\approx \pi/(2N\delta)$. Using Eq.~\eqref{eq.sens_main_txt}, we calculate the sensitivity for each atom number based on Bayesian estimation with $n_m=20$ and $n_m=500$ measurements (see Appendix~\ref{sec.bayesian_N_1} for an example). For a fixed system size $N$, increasing the number of measurements does not change $T_\star$ or the maximum gradient, but reduces the estimation uncertainty $\sigma$, thereby improving the sensitivity.

\begin{figure}
    \centering
    \includegraphics[width=\linewidth]{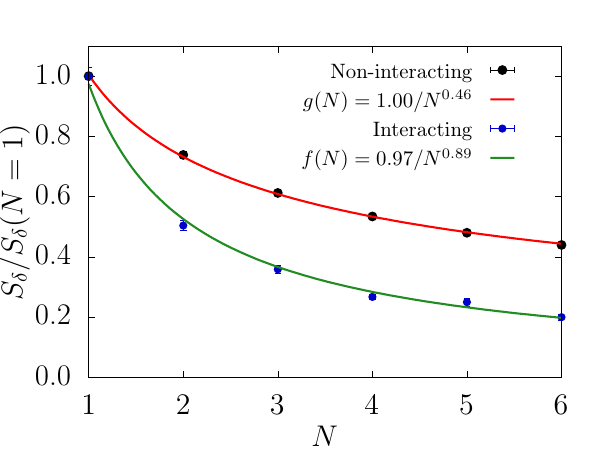}
    \caption{Sensitivity, calculated for $n_{m} = 20$, for each arrangement of $N$ atoms for both the non-interacting (black dots) and interacting cases (blue dots). Each curves are normalized with the single atom sensitivity, $S_{\delta}(N = 1)$. For each case a fitting is provided with the scaling of $N$ calculated. Parameters correspond to those found in Tab.~\ref{tab:timing_of_rabi_and_ramsey}}
    \label{fig:sensitvity}
\end{figure}

Finally, we compare interacting and non-interacting atomic ensembles to evaluate the resulting sensitivity enhancement in Fig.~\ref{fig:sensitvity}. 
For non-interacting atoms, each atom acts as an independent probe, therefore the sensitivity is limited the fundamental measurement uncertainty (quantum projection noise). Consequently, $n_m$ repetitions with $N$ atoms provide $Nn_m$ independent measurement leading to the standard quantum limit scaling $S^{\mathrm{NI}}\propto 1/\sqrt{Nn_m}$ (see Sec.~\ref{sec:sensitivty}). In the Bayesian analysis, we account for this by considering $Nn_m$ single-atom measurements. In contrast, for interacting atoms, the ensemble acts as a collective probe, with an $N$-fold enhancement in phase accumulation, leading to the ideal scaling $S^{\mathrm{I}}\propto 1/(N\sqrt{n_m})$. Accordingly, the Bayesian analysis is performed using $n_m$ collective measurements for each system size $N$. This approach allows us to compare the sensitivity of independent particles with that of a correlated many-body system as a function of particle number. The sensitivity is evaluated for each atomic configuration under a common detuning, $\delta/(2\pi) = 0.1$ MHz, chosen such that all configurations have a full Ramsey sequence within experimental lifetime realizations. 
%
%
Figure~\ref{fig:sensitvity} shows the sensitivity obtained from the Bayesian analysis as a function of $N$ for non-interacting (red) and interacting (green) atomic ensembles. The sensitivity is evaluated for each atomic configuration at a common detuning, $\delta/(2\pi) = 0.1$ MHz. We observe that the sensitivity improves with increasing $N$ for both cases. Fitting the numerical results  to a power law in $N$, we obtain exponents $-0.46$ and $-0.89$ for the non-interacting and interacting cases, respectively. 
We note that these fitted exponents describe the effective scaling over the considered range of $N$, rather than the asymptotic behavior. In particular, for non-interacting atoms, the local exponent of the Bayesian uncertainty depends on the number of measurements, approaching $-1/2$ only in the limit of a large number of measurements (see Appendix~\ref{sec:analysis_sensitivity}). Additionally, the parameters used in Fig.~\ref{fig:sensitvity} are optimized for shorter experimental times, resulting in a nonideal GHZ state. A higher preparation fidelity can be achieved by appropriately optimizing $R$, at the expense of longer preparation times, recovering the ideal $1/N$ sensitivity scaling, as shown in Appendix~\ref{sec:analysis_sensitivity}. These results demonstrate that metrological enhancement consistent with Heisenberg scaling can be obtained within current state-of-the-art experiments.
\section{Conclusion}
\label{conclusions}


In this work, we propose a sensing protocol to measure energy shifts of Rydberg atom levels using maximally entangled GHZ states prepared under a single facilitation detuning. Such shifts can be induced, for example by electromagnetic fields.
Our protocol exhibits a sensitivity scaling consistent with the Heisenberg limit - $1/N$.
Central to our approach is the arrangement of Rydberg atoms, located at the vertices of a regular polygon which provides a rotational symmetry that ensures equivalent interaction environments across the atomic ensemble. This geometry provides a natural setup for a collective facilitation scheme based on a single global detuning, eliminating the need for site-dependent facilitation conditions.
%
%

Under this collective facilitation condition, a maximally entangled GHZ state can be prepared using a single $\pi/2$ pulse. The field-induced energy shift then introduces a detuning $\delta$ that generates an $N$-fold enhanced relative phase accumulation, $N\delta t$, between the GHZ-state components. A subsequent $\pi/2$ pulse maps this  phase onto measurable a ground-state population, providing a direct signature of the electromagnetically induced energy shift.
We employ Bayesian inference to quantify the uncertainty in the estimated detuning and evaluate the sensitivity of our sensing protocol. 

Beyond the demonstrated Heisenberg scaling, an analysis of the practical performance of the sensor is demonstrated. Smaller detunings $\delta$ require longer interrogation times $T$ to accumulate a measurable phase, which leads to the need of optimizing the time scale of the Ramsey protocol to align with lifetimes of Rydberg tweezer experiments~\cite{wilson2022trapping}. This can be obtained either through a larger van der Waals coefficient $C_6$, associated with higher Rydberg states, or by reducing the interatomic separation $R$.
This could be achieved by using Rydberg states exhibiting F\"orster resonances~\cite{anderson2002dephasing, walker2005zero, vogt2007electric, vanDitzhuijzen2008spatially, ryabtsev2010observation, nipper2012highly, nipper_atomic_2012,kitson2026rydberg}, which can enhance interactions over larger distances and increase the Rydberg blockade radius. While increasing the Rabi frequency $\Omega$ can shorten the preparation time, it must remain compatible with the conditions required for collective facilitation. These competing dependencies highlight the tunability of the proposed scheme and provide a framework for optimizing its operating range, interrogation times, and sensitivity with approaches such as optimal control~\cite{mukherjee2020bayesian, khazali2026optimal, omran_generation_2019}.

The spatial configurability of tweezer arrays offers a natural extension of the proposed sensing protocol to electric-field gradiometry~Ref.~\cite{kitson2026rydberg}, with a spatial resolution set by the micron scale spacing of the Rydberg atom array. Comparing the resulting estimates of the field-induced detuning would then enable the measurement of spatial variations in the electric field, extending the proposed sensor to gradiometry (spatially resolved quantum sensing). 
As demonstrated in~\cite{ocola2024control}, entanglement-assisted measurements can be used to characterize electric-field gradients. Beyond its application to electric-field sensing, the proposed protocol could also serve as a complementary tool for neutral-atom quantum computing, where unwanted electric fields can shift Rydberg energy levels and affect coherent control. The enhanced sensitivity of our approach to field-induced detunings could therefore provide additional tolls for characterizing local electric-field environments, calibration and compensation of external fields in Rydberg-based quantum processors.

\begin{acknowledgments}
This work was supported in part by the U.S. National Science Foundation under Grant No.\,PHY-2207476.  The authors also acknowledge support from the National Institute of Standards and Technology. LA acknowledges the Julian Schwinger Foundation grant JSF-18-12-0011. GB acknowledges financial support by the Federal Ministry of Research, Technology, and Space (BMFTR) (Grants 01N125287A and 01N125169), by the Deutsche Forschungsgemeinschaft (DFG -- German Research Foundation) [Grants BI 647/6-1, BI 647/6-2, and Priority Program SPP 1929 (GiRyd)].

\end{acknowledgments}

\bibliography{rydberg}



\appendix


\section{Construction of the symmetry-reduced Hamiltonian}
\label{app:reduced_hamiltonian}

We detail here the construction of the reduced Hamiltonian governing the
dynamics of $N$ globally driven Rydberg atoms separated by a distance $R$ arranged at the vertices of a
regular polygon. We exploit the spatial symmetries of the system to restrict
the dynamics to the symmetry sector containing the fully unexcited and fully
excited states. Within this subspace, the Hamiltonian can be written as
\begin{equation}
H_{\mathrm{red}}
=
\hbar \Delta \textbf{D}
+
\hbar \frac{\Omega}{2} \textbf{Q},
\label{eq:Hred}
\end{equation}
where $\textbf{D}$ contains the diagonal energies of the symmetry-reduced
configurations, while $\textbf{Q}$ accounts for the laser-induced couplings between
them. In the following, we provide an explicit prescription for constructing
both matrices for arbitrary $N$.

\subsection{Interaction coefficients at the resonance condition}
\label{app:interaction_coefficients}

For a regular polygon, the interaction depends only on the polygon separation,
i.e., the number of steps along the polygon separating two atoms. For atoms
$i$ and $j$, we define this separation as
\begin{equation}
m(i,j)
=
\min\left(
|i-j|,
N-|i-j|
\right),
\label{eq:polygon_separation}
\end{equation}
with
\begin{equation}
m=1,\ldots,\left\lfloor\frac{N}{2}\right\rfloor.
\end{equation}
The corresponding distance and interaction strength are
\begin{equation}
R_m
=
R
\frac{\sin(m\pi/N)}{\sin(\pi/N)},
\qquad
V_m
=
\frac{C_6}{R_m^6}.
\label{eq:rm_Vm}
\end{equation}

Expressing all interactions relative to the nearest-neighbor interaction, we
introduce
\begin{equation}
q_m
\equiv
\frac{V_m}{V_1}
=
\left[
\frac{\sin(\pi/N)}
{\sin(m\pi/N)}
\right]^6.
\label{eq:qm}
\end{equation}

The resonance condition between the fully unexcited state
$|\mathrm{GS}\rangle=|0\cdots 0\rangle$ and the fully excited state
$|\mathrm{FES}\rangle=|1\cdots 1\rangle$ is
\begin{equation}
N\hbar\Delta
=
\sum_{i<j}V_{ij}.
\label{eq:endpoint_resonance}
\end{equation}

Since every atom is equivalent in a regular polygon, the total interaction
energy can be obtained from the interaction energy associated with any single
atom. Equation~\eqref{eq:endpoint_resonance} can therefore be written as
\begin{equation}
\hbar\Delta
=
\frac{1}{2}
\sum_{j\neq i}V_{ij},
\label{eq:resonance_single_atom}
\end{equation}
where the factor $1/2$ accounts for the fact that each interacting pair is
counted once from each of its two atoms.

Using $V_m=V_1q_m$, Eq.~\eqref{eq:resonance_single_atom} gives
\begin{equation}
\hbar\Delta
=
\frac{V_1}{2}
\sum_{j\neq i}
q_{m(i,j)}.
\label{eq:resonance_q}
\end{equation}
%

It is convenient to introduce the dimensionless interaction coefficient
\begin{equation}
\lambda_m
\equiv
\frac{V_m}{\hbar\Delta}.
\label{eq:lambda_definition}
\end{equation}
At the resonance condition, Eqs.~\eqref{eq:resonance_q} give
\begin{equation}
\lambda_m
=
\frac{2q_m}
{\displaystyle\sum_{j\neq i}q_{m(i,j)}}
.
\label{eq:lambda_general}
\end{equation}
Thus, once the resonance condition is imposed, all interaction coefficients
entering the reduced Hamiltonian are determined solely by the polygon
geometry.

\subsection{Symmetry-reduced basis and diagonal matrix \texorpdfstring{$D$}{D}}
\label{app:D_matrix}

A microscopic many-body configuration is represented by the binary string
\begin{equation}
s=(n_1,n_2,\ldots,n_N),
\qquad
n_i\in\{0,1\},
\label{eq:binary_configuration}
\end{equation}
where $n_i=0$ denotes an atom in the ground state and $n_i=1$ an atom in the
Rydberg state. The number of Rydberg excitations in a configuration is
\begin{equation}
k(s)
=
\sum_{i=1}^{N}n_i.
\label{eq:k_configuration}
\end{equation}

Configurations related by rotations or reflections of the polygon have the
same diagonal energy and equivalent couplings under the global laser field.
We denote by $\mathcal{O}_{\alpha}$ the set of all microscopic
configurations related by these symmetry operations and introduce the
normalized state
\begin{equation}
|\alpha\rangle
=
\frac{1}{\sqrt{M_\alpha}}
\sum_{s\in\mathcal{O}_\alpha}
|s\rangle,
\qquad
M_\alpha
=
|\mathcal{O}_\alpha|.
\label{eq:orbit_state}
\end{equation}
Here, $M_\alpha$ denotes the number of microscopic configurations belonging
to the orbit $\mathcal{O}_{\alpha}$. All configurations within the same
orbit contain the same number of excitations, denoted by $k_\alpha$.

For a given reduced configuration, we define $p_m(\alpha)$ as the number of
pairs of excited atoms separated by polygon distance $m$,
\begin{equation}
p_m(\alpha)
=
\sum_{i<j}
n_i n_j
\delta_{m,m(i,j)},
\label{eq:pm_alpha}
\end{equation}
where any representative configuration
$s\in\mathcal{O}_{\alpha}$ may be used.

The diagonal matrix elements of $\textbf{D}$ are therefore
\begin{equation}
D_{\alpha\alpha}
=
-k_\alpha
+
\sum_{m=1}^{\lfloor N/2\rfloor}
p_m(\alpha)\lambda_m
.
\label{eq:D_general}
\end{equation}
Using Eq.~\eqref{eq:lambda_general}, this can be written directly in terms of
the polygon geometry as
\begin{equation}
D_{\alpha\alpha}
=
-k_\alpha
+
\sum_{m=1}^{\lfloor N/2\rfloor}
p_m(\alpha)
\frac{2q_m}
{\displaystyle\sum_{j\neq i}q_{m(i,j)}}
.
\label{eq:D_q}
\end{equation}
The off-diagonal elements of $\textbf{D}$ vanish,
\begin{equation}
D_{\alpha\beta}=0,
\qquad
\alpha\neq\beta.
\label{eq:D_offdiag}
\end{equation}

Thus, the construction of $\textbf{D}$ requires only the excitation number
$k_\alpha$ and the number $p_m(\alpha)$ of excited pairs at each polygon
separation.

\subsubsection{Example \texorpdfstring{$N=4$}{N=4}}
\label{sec:app_4atoms}

As an example, consider a square ($N=4$). In this case,
\begin{equation}
q_1=1,
\qquad
q_2=\frac{1}{8}.
\end{equation}
The resonance condition gives
\begin{equation}
\sum_{j\neq i}q_{m(i,j)}
=
2q_1+q_2
=
\frac{17}{8},
\end{equation}
and hence
\begin{equation}
\lambda_1=\frac{16}{17},
\qquad
\lambda_2=\frac{2}{17}.
\end{equation}

For the two-excitation configuration $1100$, the two excited atoms are
nearest neighbors, such that
\begin{equation}
p_1=1,
\qquad
p_2=0.
\end{equation}
It follows that
\begin{equation}
D_{1100}
=
-2+\lambda_1
=
-\frac{18}{17}.
\end{equation}
For the configuration $1010$, the two excited atoms are diametrically
opposite, and therefore
\begin{equation}
p_1=0,
\qquad
p_2=1,
\end{equation}
which gives
\begin{equation}
D_{1010}
=
-2+\lambda_2
=
-\frac{32}{17}.
\end{equation}
This illustrates that configurations containing the same number of Rydberg
excitations can have different diagonal energies depending on their spatial
arrangement.

\begin{figure*}[ht]
    \centering
    \includegraphics[scale=0.2]{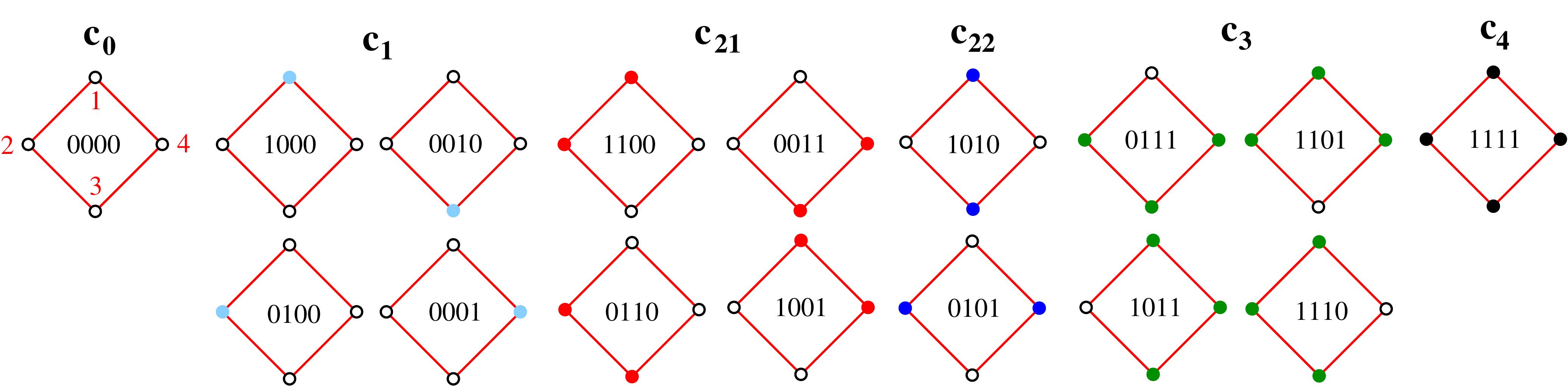}
    \caption{All the different states of four atoms located at the corners of a square sorted into groups whose dipolar energies are equal. The binary labeling, $n_{1}n_{2}n_{3}n_{4}$, of each state is written inside each square and the numbering of the atoms around the square is shown for the leftmost square. The corners of each square have either an open circle denoting an atom in its ground state or a filled, colored circle denoting an excited-state atom. Each dipolar energy group is color-coded and labeled at the top with its amplitude in the excitation basis. The amplitudes of all the states in a given group will be equal by symmetry. These groups are the following: ${\bf c}_{0}$ - all atoms in their ground states, ${\bf c}_{1}$ - One atom excited, ${\bf c}_{21}$ - two atoms excited and next to each other, ${\bf c}_{22}$ - two atoms excited and separated by a square diagonal, ${\bf c}_{3}$ - three atoms excited, and ${\bf c}_{4}$ - all four atoms excited.}
    \label{square_excitations}
\end{figure*}

\subsection{Laser-coupling matrix \texorpdfstring{$\textbf{Q}$}{Q}}
\label{app:Q_matrix}

The off-diagonal contribution to the Hamiltonian is generated by the global
laser drive,
\begin{equation}
H_{\Omega}
=
\hbar\frac{\Omega}{2}
\sum_{i=1}^{N}\sigma_i^x.
\label{eq:H_Omega}
\end{equation}
Since each operator $\sigma_i^x$ changes the number of Rydberg excitations by
one, the matrix $\textbf{Q}$ couples only reduced states whose excitation numbers
differ by one.

Consider two reduced states $|\alpha\rangle$ and $|\beta\rangle$ satisfying
\begin{equation}
k_\beta=k_\alpha+1.
\end{equation}

We define $L_{\alpha\beta}$ as the total number of single-atom excitations
that connect configurations belonging to $\mathcal{O}_{\alpha}$ with
configurations belonging to $\mathcal{O}_{\beta}$. In practice, one considers
all configurations in $\mathcal{O}_{\alpha}$ and counts how many possible
$|0\rangle\rightarrow|1\rangle$ transitions produce a configuration contained
in $\mathcal{O}_{\beta}$.

The corresponding coupling coefficient is then
\begin{equation}
Q_{\alpha\beta}
=
\frac{L_{\alpha\beta}}
{\sqrt{M_\alpha M_\beta}}
.
\label{eq:Q_general}
\end{equation}

As a simple example, consider $N=4$. The fully unexcited orbit is
$\mathcal{O}_{\mathrm{GS}}=\{0000\}$, while the one-excitation orbit is
$\mathcal{O}_1=\{1000,0100,0010,0001\}$. Hence,
$M_{\mathrm{GS}}=1$, $M_1=4$, and $L_{\mathrm{GS},1}=4$. Therefore,
\begin{equation}
Q_{\mathrm{GS},1}
=
\frac{4}{\sqrt{1\times 4}}
=
2,
\end{equation}
which gives
\begin{equation}
\langle 1|H_{\Omega}|\mathrm{GS}\rangle
=
\hbar\Omega.
\end{equation}

While from $\mathcal{O}_1=\{1000,0100,0010,0001\}$ to the two-excitation sector that contains
two distinct orbits: the adjacent configurations
$\mathcal{O}_{2,a}=\{1100,0110,0011,1001\}$ and the opposite configurations
$\mathcal{O}_{2,o}=\{1010,0101\}$. Therefore,
\begin{equation}
Q_{1,2a}
=
\frac{8}{\sqrt{4\cdot4}}
=
2,
\qquad
Q_{1,2o}
=
\frac{4}{\sqrt{4\cdot2}}
=
\sqrt{2}.
\end{equation}
The corresponding couplings are
\begin{equation}
\langle 2,a|H_\Omega|1\rangle=\hbar\Omega,
\qquad
\langle 2,o|H_\Omega|1\rangle=
\hbar\frac{\Omega}{\sqrt{2}}.
\end{equation}

The remaining elements of $\textbf{Q}$ are obtained analogously by counting the single-atom transitions connecting the corresponding symmetry orbits. At the endpoint resonance, the complete reduced Hamiltonian is therefore
\begin{equation}
H_{\mathrm{red}} =
\hbar\Delta \textbf{D}+\frac{\hbar\Omega}{2}\textbf{Q}.
\label{eq:Hred_dimensionless}
\end{equation}

\subsection{Effective coupling between the ground state and fully excited state}
\label{app:effective_coupling}

When the intermediate excitation manifolds are sufficiently
detuned, they can be perturbatively eliminated.
Since each laser-induced transition changes the excitation
number by one, the effective coupling between
$|\mathrm{GS}\rangle$ and $|\mathrm{FES}\rangle$
first appears at order $N$,

\begin{equation}
J_{\mathrm{eff}}
\simeq
A_N\frac{\Omega^N}{\Delta^{N-1}},
\label{eq:Jeff_general}
\end{equation}

where the dimensionless coefficient $A_N$ accounts for
all virtual excitation pathways and is given by

\begin{equation}
A_N =
\frac{1}{2^N}
\sum_{\alpha_1,\ldots,\alpha_{N-1}}
\frac{
Q_{\mathrm{GS}\alpha_1}
Q_{\alpha_1\alpha_2}
\cdots
Q_{\alpha_{N-1}\mathrm{FES}}
}{
\displaystyle
\prod_{k=1}^{N-1}(-D_{\alpha_k\alpha_k})
}.
\label{eq:AN_general}
\end{equation}

Here, $\alpha_k$ runs over the symmetry-reduced configurations
containing $k$ excitations. Thus, $A_N$ is determined entirely
by the polygon geometry through the coefficients
$D_{\alpha\alpha}$ and $Q_{\alpha\beta}$ derived above. For convenience, we note the first six values of $A_{N}$: 1.0, 1.15, 1.21, 1.18, 1.09, 0.94.


\subsection{Four atoms facilitation regime explicit derivation}
\label{sec:four_atom_facilitation}

As an example of $N$-atom facilitation we consider the case of four atoms located at the corners of a square of side $R$. In this arrangement each atom sees two neighbors located a distance $R$ away from it and one atom a distance $\sqrt{2}R$ away. This is the lowest number of atoms lying in a plane that cannot all be equidistant from each other. However, because of the symmetry, each atom sees the other atoms arranged in the same way in relation to itself and this is what makes a facilitation pulse accomplished using a common detuning possible.

\begin{figure*}[ht]
    \centering

    \includegraphics[width=0.31\textwidth]{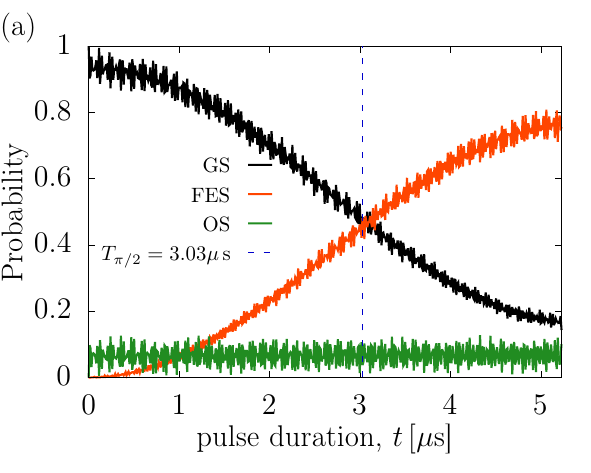}
    \hfill
    \includegraphics[width=0.31\textwidth]{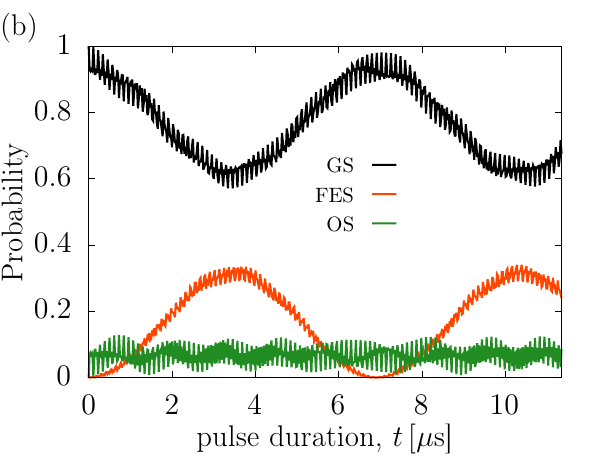}
    \hfill
    \includegraphics[width=0.31\textwidth]{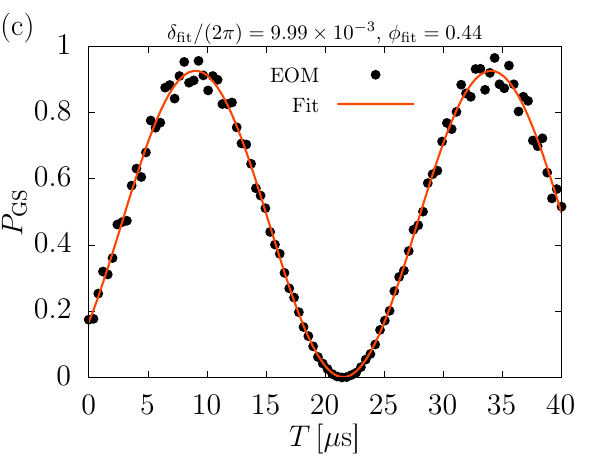}
    \caption{(a) State dynamics for $\delta/(2\pi) = 0.01$ MHz and (b) $\delta/(2\pi) = 0.03$ MHz. The vertical dashed blue line indicates the time at which the GS and FES are equal. (c) The Ramsey sequence for $\delta/(2\pi) = 0.01$ MHz, the points are the equations of motion which are complemented by the fitted line. Parameters: $R = 10 \, \mu$m.}
    \label{fig:N4_rabi_ramsey_delta_included}
\end{figure*}

\begin{widetext}
When the general equations of motion (Eqs.\,(\ref{final_eoms})) are applied to this case there are $2^{4}=16$ equations of motion.
\begin{eqnarray*}
i\hbar\dot{c}_{0000}
&=&
\tfrac{1}{2}\hbar\Omega
\left(
c_{1000}+c_{0100}+c_{0010}+c_{0001}
\right)\\
i\hbar\dot{c}_{0001}
&=&
-\hbar\Delta c_{0001} +
\tfrac{1}{2}\hbar\Omega
\left(
c_{1001}+c_{0101}+c_{0011}+c_{0000}
\right)\\
i\hbar\dot{c}_{0010}
&=&
-\hbar\Delta c_{0010} +
\tfrac{1}{2}\hbar\Omega
\left(
c_{1010}+c_{0110}+c_{0000}+c_{0011}
\right)\\
i\hbar\dot{c}_{0011}
&=&
-2\hbar\Delta c_{0011} +
\tfrac{1}{2}\hbar\Omega
\left(
c_{1011}+c_{0111}+c_{0001}+c_{0010}
\right) + V_{34}c_{0011}\\
i\hbar\dot{c}_{0100}
&=&
-\hbar\Delta c_{0100} +
\tfrac{1}{2}\hbar\Omega
\left(
c_{1100}+c_{0000}+c_{0110}+c_{0101}
\right)\\
i\hbar\dot{c}_{0101}
&=&
-2\hbar\Delta c_{0101} +
\tfrac{1}{2}\hbar\Omega
\left(
c_{1101}+c_{0001}+c_{0111}+c_{0100}
\right) + V_{24}c_{0101}\\
i\hbar\dot{c}_{0110}
&=&
-2\hbar\Delta c_{0110} +
\tfrac{1}{2}\hbar\Omega
\left(
c_{1110}+c_{0010}+c_{0100}+c_{0111}
\right) + V_{23}c_{0110}\\
i\hbar\dot{c}_{0111}
&=&
-3\hbar\Delta c_{0111} +
\tfrac{1}{2}\hbar\Omega
\left(
c_{1111}+c_{0011}+c_{0101}+c_{0110}
\right)\\ 
&+& 
\left(V_{23}+V_{24}+V_{34}\right)
c_{0111}\\
i\hbar\dot{c}_{1000}
&=&
-\hbar\Delta c_{1000} +
\tfrac{1}{2}\hbar\Omega
\left(
c_{0000}+c_{1100}+c_{1010}+c_{1001}
\right)\\
i\hbar\dot{c}_{1001}
&=&
-2\hbar\Delta c_{1001} +
\tfrac{1}{2}\hbar\Omega
\left(
c_{0001}+c_{1101}+c_{1011}+c_{1000}
\right) + V_{14}c_{1001}\\
i\hbar\dot{c}_{1010}
&=&
-2\hbar\Delta c_{1010} +
\tfrac{1}{2}\hbar\Omega
\left(
c_{0010}+c_{1110}+c_{1000}+c_{1011}
\right) + V_{13}c_{1010}\\
i\hbar\dot{c}_{1011}
&=&
-3\hbar\Delta c_{1011} +
\tfrac{1}{2}\hbar\Omega
\left(
c_{0011}+c_{1111}+c_{1001}+c_{1010}
\right)\\ 
&+& 
\left(V_{13}+V_{14}+V_{34}\right)
c_{1011}\\
i\hbar\dot{c}_{1100}
&=&
-2\hbar\Delta c_{1100} +
\tfrac{1}{2}\hbar\Omega
\left(
c_{0100}+c_{1000}+c_{1110}+c_{1101}
\right) + V_{12}c_{1100}\\
i\hbar\dot{c}_{1101}
&=&
-3\hbar\Delta c_{1101} +
\tfrac{1}{2}\hbar\Omega
\left(
c_{0101}+c_{1001}+c_{1111}+c_{1100}
\right)\\ 
&+& 
\left(V_{12}+V_{14}+V_{24}\right)
c_{1101}\\
i\hbar\dot{c}_{1110}
&=&
-3\hbar\Delta c_{1110} +
\tfrac{1}{2}\hbar\Omega
\left(
c_{0110}+c_{1010}+c_{1100}+c_{1111}
\right)\\ 
&+& 
\left(V_{12}+V_{13}+V_{23}\right)
c_{1110}\\
i\hbar\dot{c}_{1111}
&=&
-4\hbar\Delta c_{1111} +
\tfrac{1}{2}\hbar\Omega
\left(
c_{0111}+c_{1011}+c_{1101}+c_{1110}
\right)\\ 
&+& 
\left(V_{12}+V_{13}+V_{14}+V_{23}+V_{24}+V_{34}\right)
c_{1111}
\end{eqnarray*}
\end{widetext}
These equations can be simplified due to the symmetry of arranging the atoms at the corners of a square. Many of the amplitudes appearing in the above equations will be equal due to this symmetry. Figure~\ref{square_excitations} displays all of the states for four atoms at the corners of a square divided into groups where the dipolar interaction energy is the same and so the amplitudes of all of the states in each group will be the same. 

\begin{figure*}[ht]
    \centering
    \includegraphics[width=.9\linewidth]{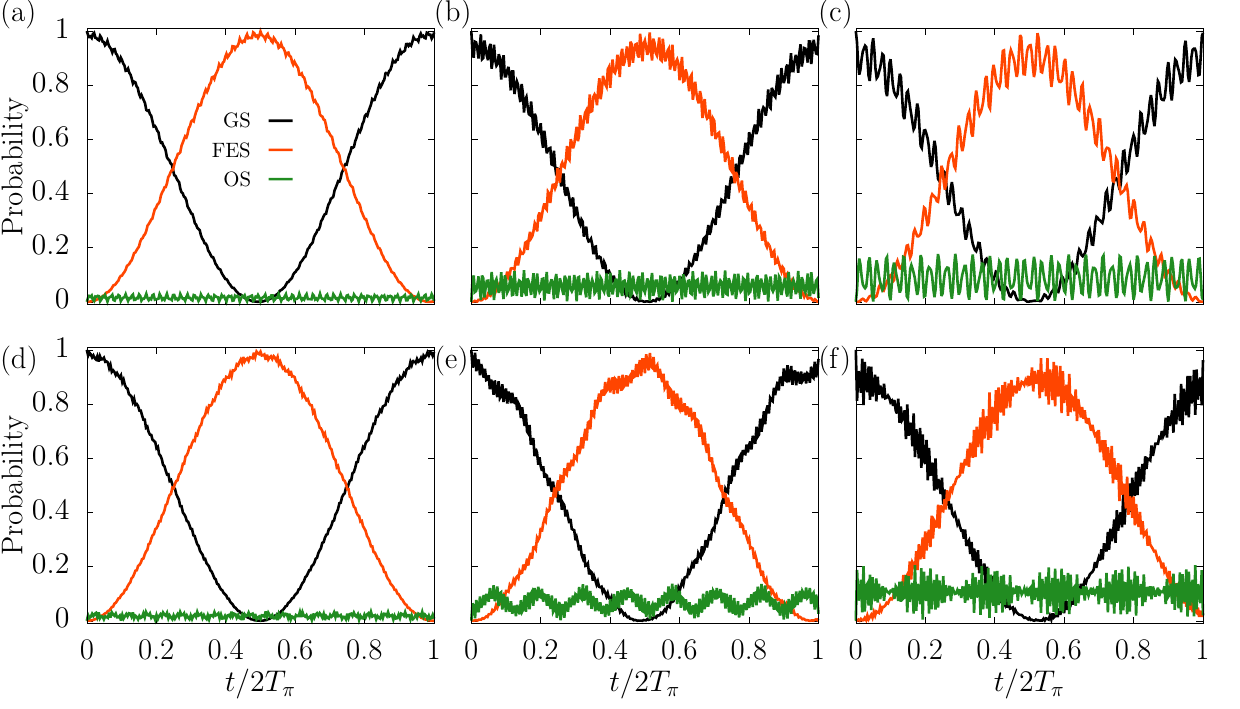}
    \caption{State dynamics of the ground (GS - black line) and fully excited states (FES - red line) plus combined population of the remaining states (OS - green line) for different values of the ratio $\Omega/V$ where $V = C_{6}/R^{6}$. The x-axis covers a single period, where two full population transfer occurs. \textbf{Top:} $N = 3$ atoms. \textbf{Bottom:} $N = 4$ atoms. \textbf{Columns:} (a)(d) $\Omega/V = 0.1$ and $R = 8.96 \mu$m. (b)(e) $\Omega/V = 0.2$ and $R = 10.05 \mu$m. (c)(f) $\Omega/V = 0.25$ and $R = 10.43 \mu$m. Parameters: $\delta / (2\pi) = 0$ MHz.}
    \label{fig:fast_oscillations}
\end{figure*}

The simplified equations can be expressed in terms of ``excitation amplitudes'' whose labels are shown at the top of each group in Fig.~\ref{square_excitations}. These amplitudes are given by
\begin{eqnarray*}
c_{0}
&=&
\tilde{c}_{0000}\\
c_{1}
&=&
\tfrac{1}{\sqrt{4}}
\left(
\tilde{c}_{1000} +
\tilde{c}_{0100} +
\tilde{c}_{0010} +
\tilde{c}_{0001}
\right)\\
c_{21}
&=&
\tfrac{1}{\sqrt{4}}
\left(
\tilde{c}_{1100} +
\tilde{c}_{0110} +
\tilde{c}_{0011} +
\tilde{c}_{1001}
\right)\\
c_{22}
&=&
\tfrac{1}{\sqrt{2}}
\left(
\tilde{c}_{1010} +
\tilde{c}_{0101}
\right)\\
c_{3}
&=&
\tfrac{1}{\sqrt{4}}
\left(
\tilde{c}_{0111} +
\tilde{c}_{1011} +
\tilde{c}_{1101} +
\tilde{c}_{1110}
\right)\\
c_{4}
&=&
\tilde{c}_{1111}
\end{eqnarray*}
We can rewrite the EOMs in terms of these amplitudes as will be seen below.

In the square arrangement there are two basic dipolar energies: (1) two atoms at neighboring corners of the square a distance $R$ apart, and (2) two atoms across the diagonal of the square a distance $\sqrt{2}R$ apart. In the first case, the dipolar energy will be $V\equiv C_{6}/R^{6}$ and, in the second case, we have $V^{\prime}=C_{6}/(\sqrt{2}R)^{6}=V/8$. Thus we see that 
\begin{equation*}
V_{12} = V_{23} = V_{34} = V_{14} = V
\quad{\rm and}\quad
V_{13} = V_{24} = V^{\prime} = \frac{V}{8}
\end{equation*}
To create a facilitation pulse we adjust $\Delta=\Delta_{0}$ so that 
\begin{eqnarray*}
4\hbar\Delta_{0}
&=&
V_{12}+V_{13}+V_{14}+V_{23}+V_{24}+V_{34}\\
&=& 
4V + 2V^{\prime} = \frac{17}{4}V
\quad{\rm so\ that}\\
V 
&=& 
\tfrac{16}{17}\hbar\Delta_{0}
\quad{\rm and}\\
V^{\prime}
&=&
\tfrac{2}{17}\hbar\Delta_{0}
\end{eqnarray*}
We can use these relationships to rewrite the EOMs.

Using the definition of the excitation amplitudes and the full equations of motion we can derive excitation-amplitude equations of motion. They are
\begin{eqnarray}
i\dot{c}_{0}
&=&
\Omega c_{1}\nonumber\\
i\dot{c}_{1}
&=&
-\Delta c_{1} +
\Omega
(c_{0} + c_{21} + \tfrac{1}{\sqrt{2}}c_{22})\nonumber\\
i\dot{c}_{21}
&=&
-(2\Delta-\tfrac{16}{17}\Delta_{0})c_{21} +
\Omega
\left(
c_{1} + c_{3}
\right)\nonumber\\
i\dot{c}_{22}
&=&
-(2\Delta-\tfrac{2}{17}\Delta_{0})c_{22} +
\tfrac{1}{\sqrt{2}}\Omega
(c_{1} + c_{3})\nonumber\\
i\dot{c}_{3}
&=&
-(3\Delta-2\Delta_{0})c_{3} +
\Omega(c_{21} + \tfrac{1}{\sqrt{2}}c_{22} + c_{4})\nonumber\\
i\dot{c}_{4}
&=&
-4(\Delta-\Delta_{0})c_{4} +
\Omega c_{3}
\label{exc_amp_eqs}
\end{eqnarray}
The symmetry of the polygonal arrangement of atoms has resulted in a significant reduction in the number of equations of motion. This system is precisely equivalent to the original set of EOMs.

\begin{figure*}[ht]
    \centering

    \includegraphics[width=0.31\textwidth]{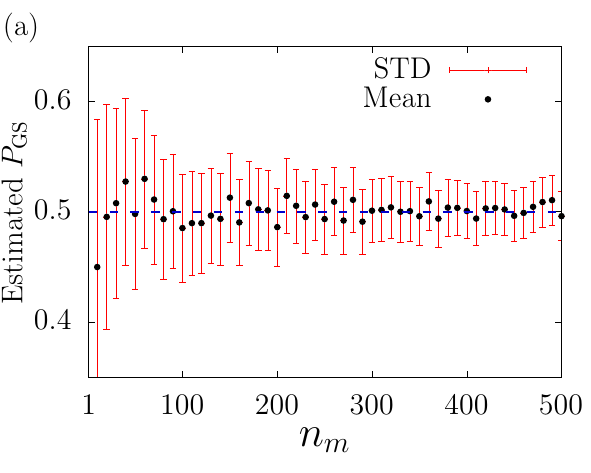}
    \hfill
    \includegraphics[width=0.31\textwidth]{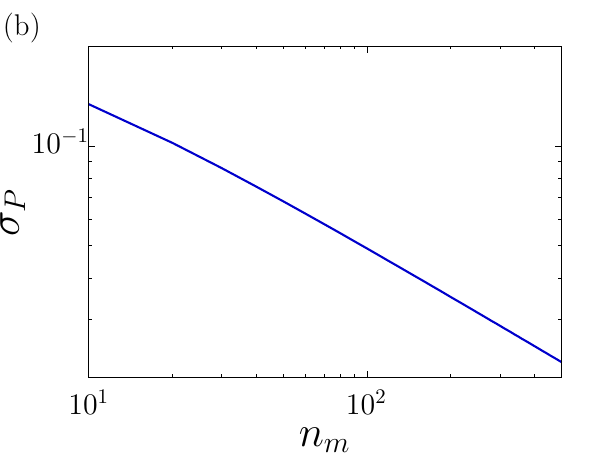}
    \hfill
    \includegraphics[width=0.31\textwidth]{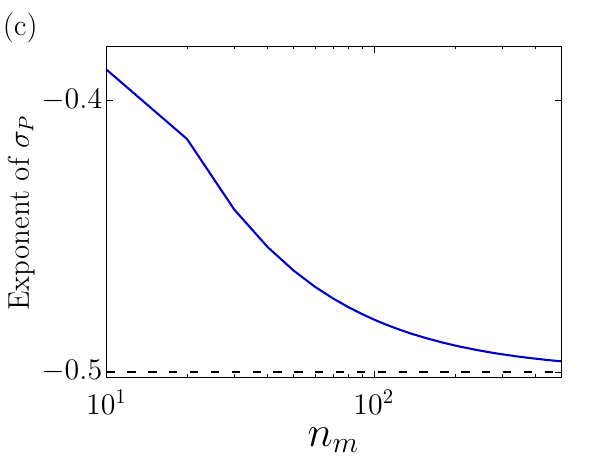}
    \caption{Bayesian analysis for estimating $P_{\mathrm{GS}} = 0.5$ using $N = 1$ atom. (a) The mean estimated value plus the standard deviation for each iteration ($n_{m}$) of Bayes' theorem (Eq.~\eqref{eq.bayes_theorem}). (b) The standard deviation $\sigma_{P}$ for $n_{m}$. (c) The exponent of $\sigma_{P}$, calculated as its gradient for $N_{\mathrm{runs}}$. Parameters: $\delta/(2\pi) = 0.1$ MHz.}
    \label{fig:bayesian}
\end{figure*}

\section{Effects of \texorpdfstring{$\delta$}{delta} in the \texorpdfstring{$\pi/2$}{pi/2} pulse}
\label{sec:delta_in_pi_pulse}

In the main text, we have set $\delta=0$ during the $\pi/2$ pulse under the assumption that its effects can be compensated for by adjusting the laser detuning based on an approximate knowledge of its value. Here, we investigate the effects of a nonzero $\delta$ on the preparation of the GHZ state.
Fig.~\ref{fig:N4_rabi_ramsey_delta_included}(a) and (b) show the state dynamics under $\delta/(2\pi) = 0.01$ and $\delta/(2\pi) = 0.03$ MHz. respectively. For the weaker shift, the dynamics no longer undergo a complete population inversion, as the atoms are slightly shifted away from the facilitation condition, while still allowing the formation of the GHZ state that is required for the $\pi/2$ pulse. However, increasing the detuning further no longer allows the formation of an ideal GHZ state. 
Therefore, for sufficiently small values of $\delta$, the Ramsey sequence can be performed with a nearly ideal GHZ state, as illustrated in Fig.~\ref{fig:N4_rabi_ramsey_delta_included}(c), where the system is subjected to $\delta/(2\pi)=0.01$ MHz during the $\pi/2$ pulses. Nonetheless, the presence of a nonzero $\delta$ imposes a constraint on the conditions under which a high-fidelity GHZ state can be prepared, which in turn may require longer Ramsey sequences. Additionally, an offset may appear in the final ground-state probability, since the application of two consecutive $\pi/2$ pulses without an intermediate interrogation time no longer yields zero ground-state probability.


\section{Entangled state preparation}
\label{sec.state_prep}

\subsection{Parameter Regimes}
\label{sec:parameter_selection_appendix}


In this section, we investigate the parameter regime that enables high-fidelity GHZ-state preparation by analyzing the interplay between the driving strength and the interaction energy. As discussed in the main text for systems of $N=3$ and $N=4$ atoms, deviations from the ideal GHZ-state dynamics arise due to the population of intermediate manifold of excitations, which lead to fast oscillations of the FES and GS. The contribution of these states depends on the ratio $\Omega/V$ and is shown in Fig.~\ref{fig:fast_oscillations} where we consider the population dynamics for $N=3$ (top row) and $N=4$ (bottom row) for increasing values of $\Omega/V=0.1,\,0.2$, and $0.25$ (from left to right). As this ratio increases, the population of intermediate states increases, affecting the resulting GHZ state. When the driving strength becomes comparable to the interaction energy scale, the effective two-level description of coherent population transfer between the GS and FSE breaks down.

\begin{figure}
    \centering
    \includegraphics[width=\linewidth]{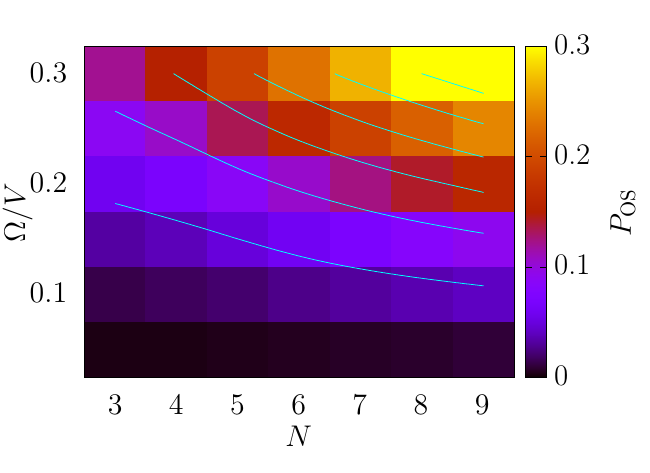}
    \caption{Averages probability of the other state contributions, for different system sizes $N$ and ratio $\Omega/V$. The cyan lines correspond to the contour lines indicating steps of 0.05. }
    \label{fig:other_states_colour_plot}
\end{figure}


We further investigate the dependence of the intermediate-state populations on the number of atoms $N$. To quantify this dependence, Fig.~\ref{fig:other_states_colour_plot} shows a color map of the average population of the intermediate states as a function of $N$ and $\Omega/V$. The contours of constant average population exhibit an exponential decay with $N$.  Therefore, increasing the number of atoms suppresses the population of intermediate states for a given $\Omega/V$, extending the parameter regime in which GHZ-state preparation is possible.

\begin{figure*}
    \centering
    \includegraphics[width=0.42\linewidth]{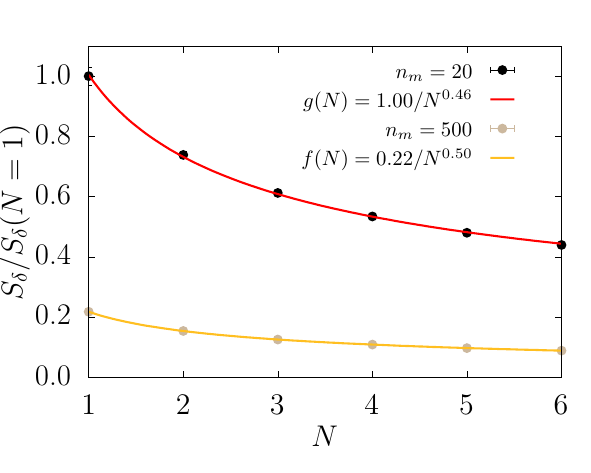}
    \hfill
    \includegraphics[width=0.42\textwidth]{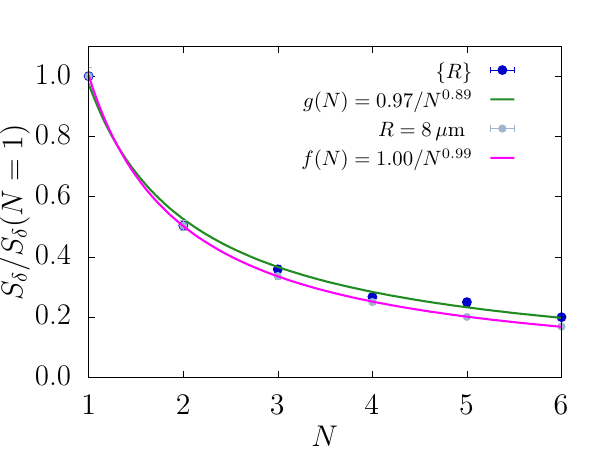}
    \caption{(a) Sensitivity of non-interacting $N$ atoms for different number measurements: $n_{m} = 20$ (black dots) and $n_{m} = 500$ (bisque dots). We fit with a power law each data set obtaining $N^{-0.46}$ and $N^{-0.50}$ respectively. (b) Sensitivity of the interacting atoms for the separations corresponding to Tab.~\ref{tab:timing_of_rabi_and_ramsey} for each atom configuration (blue dots with green fitting curve) and $R = 8 \, \mu$m set for all $N$ (gray dots with a magenta fitted curve). Parameters: $\delta / (2\pi) = 0.1$ MHz. }
    \label{fig:sensitivity_non_interacting}
\end{figure*}

\section{Derivation of Ground-state probability after Ramsey sequence formula}
\label{sec:derivation_ground_state}

Here we describe the laser protocol used in the Ramsey sequence. The first $\pi/2$-pulse drives the system from its $N$-atom ground state, $\ket{\mathrm{GS}}$, into an equal (or near equal) superposition of the ground and fully excited state $\ket{\mathrm{FES}}$, as described as 

\begin{equation*}
|\mathrm{GS}\rangle 
\piovertwo 
\tfrac{1}{2}(1-i)|\mathrm{GS}\rangle - 
\tfrac{1}{2}(1+i)|\mathrm{FES}\rangle
\end{equation*}
and also drives the excited state into

\begin{equation*}
|\mathrm{FES}\rangle 
\piovertwo 
-\tfrac{1}{2}(1+i)|\mathrm{GS}\rangle + 
 \tfrac{1}{2}(1-i)|\mathrm{FES}\rangle.
\end{equation*}
During the free evolution period, the relative phase of the fully excited state winds as follows

\begin{multline*}
\tfrac{1}{2}(1-i)|\mathrm{GS}\rangle - 
\tfrac{1}{2}(1+i)|\mathrm{FES}\rangle 
\delay\\
\tfrac{1}{2}(1-i)|\mathrm{GS}\rangle 
- 
\tfrac{1}{2}(1+i)
e^{-iN(\Delta-\Delta_{0})T}
|\mathrm{FES}\rangle.
\end{multline*}
Finally, using the actions of the $\pi/2$-pulse of each of the state given above, the second $\pi/2$-pulse turn the state after the free evolution into the following

\begin{multline*}
\tfrac{1}{2}(1-i)|\mathrm{GS}\rangle -
\tfrac{1}{2}(1+i)e^{-iN(\Delta-\Delta_{0})T}|\mathrm{FES}\rangle \piovertwo \\
\left(
-\tfrac{i}{2} + \tfrac{i}{2}e^{-iN(\Delta-\Delta_{0})T}
\right)|\mathrm{GS}\rangle
- \left(
\tfrac{1}{2} + \tfrac{1}{2}e^{-iN(\Delta-\Delta_{0})T}
\right)|\mathrm{FES}\rangle.
\end{multline*}
In which case, the ground state probability after the complete Ramsey sequence becomes

\begin{eqnarray}
P_{\mathrm{GS}}
&=&
\left|
-\tfrac{i}{2} + \tfrac{i}{2}e^{-iN(\Delta-\Delta_{0})T}
\right|^{2}\nonumber\\
&=&
\sin^{2}\left(\tfrac{1}{2}N(\Delta-\Delta_{0})T\right).
\end{eqnarray}
When $\Delta = \Delta_{0}$, the ground state probability is zero; however, for $\Delta \neq \Delta_{0}$, a perfect $\pi/2$-pulse does not produce an exact superposition of states. This corresponds into a phase shift in the above formula, and therefore, the final ground state probability is expressed as 

\begin{equation}
P_{\mathrm{GS}} = 
\sin^{2}\left(\tfrac{1}{2}N(\Delta-\Delta_{0})T + \phi\right).
\end{equation}

\section{Analysis for sensitivity calculation}

\label{sec:analysis_sensitivity}

\subsection{Bayesian Statistics for \texorpdfstring{$N = 1$}{N=1} atom}
\label{sec.bayesian_N_1}

To quantify the sensitivity of each atomic ensemble, we use a Bayesian analysis to estimate $T$. This approach is well suited to our study because it naturally incorporates repeated measurements, mirroring the data acquisition process used in experiments. Below, we give a brief description to the analysis and use it to estimate a single value of $T$ and investigate the associated error for increasing the number of iterations of the formula. 

\begin{figure*}[ht]
    \centering

    \includegraphics[width=0.42\textwidth]{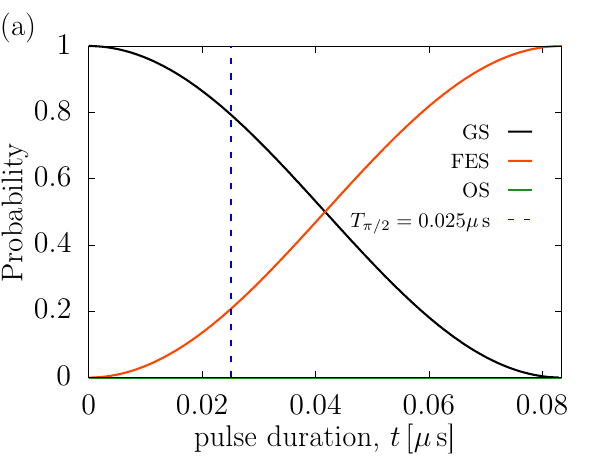}
    \hfill
    \includegraphics[width=0.42\textwidth]{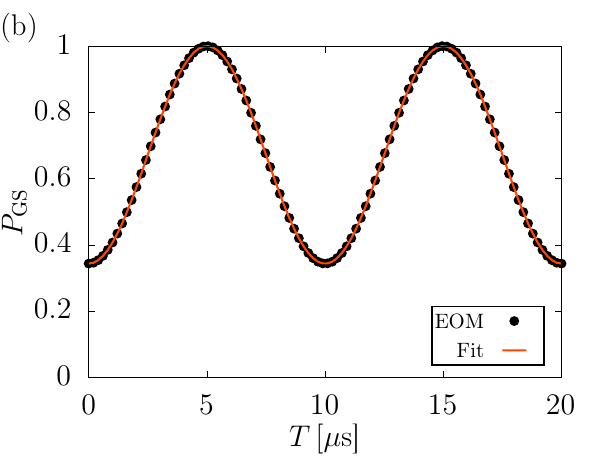}
    \caption{$N = 3$ atoms in a triangular configuration. (a) State populations of the ground state, GS (black), the fully excited state, FES (red) and the combined population of all other states OS (green). The vertical dashed line indicates the duration in which the first (and last) stage of the Ramsey sequence. (b) Ground state probability following the complete Ramsey sequence as a function of $T$. The numerical results (dots) are compared with a fitted curve. Parameters: $R = 10 \mu$m, $\delta/(2\pi) = 0.1$ MHz.}
    \label{fig:error}
\end{figure*}

The goal of Bayesian inference is to estimate the parameter $\theta \equiv T$ from a set of measured outcomes $B = \{x_{1}(\theta), x_{2}(\theta), \dots, x_{n}(\theta)\}$, where the observations correspond to measurements of the ground state population $P_{\mathrm{GS}}(T)$. Rather than providing a single estimate, Bayesian inference yields a posterior probability distribution $P(\theta|B)$, which quantifies the likelihood of different parameter values given the observed data. The posterior distribution is obtained from Bayes' theorem,

\begin{equation}
    P(\theta|B) = \frac{P(B|\theta)P(\theta)}{P(B)},
    \label{eq.bayes_theorem}
\end{equation}
where $P(\theta)$ is the prior distribution encoding any knowledge about the parameter before the measurements are performed, $P(B|\theta)$ is the likelihood of observing the data set $B$ for a given value of $\theta$, and $P(B)$ is the evidence, which acts as a normalization factor ensuring the posterior distribution integrates to unity. After processing a set of measurements, the resulting posterior distribution can be used as the prior for subsequent measurements. Repeating this procedure over $n_{m}$ progressively refines the estimate of $T$, reducing the uncertainty and causing the posterior distribution to become increasingly concentrated around the true parameter value.

To demonstrate the application of Bayes' theorem, we consider a single atom ($N = 1$) subjected to a detuning of $\delta/(2\pi) = 0.1$ MHz. The ground state probability following a Ramsey sequence is used to estimate the probability corresponding to the maximum gradient $P_{\mathrm{GS}} = 0.5$. Figure~\ref{fig:bayesian}(a), shows the mean and standard deviation of the posterior distribution as a function of the number of iterations of Bayes' theorem, up to $n_{m} = 500$. The dependence of the Bayesian estimation error $\sigma_P$ on the number of measurements $n_m$ is shown in Fig.~\ref{fig:bayesian}(b). We observe a power-law decay of $\sigma_P$ with increasing $n_m$. The corresponding scaling exponent approaches $-0.5$ for large $n_m$ (Fig.~\ref{fig:bayesian}(c)), consistent with the standard quantum limit for independent atoms.


\subsection{Linear Error Propagation}
\label{sec.linear_err_prop}

External electric, magnetic, and optical fields can induce measurable shifts in the energy levels of Rydberg states, resulting in changes in the detuning $\delta$. We therefore quantify the performance of the sensing protocol through its sensitivity to variations in $\delta$.


A collective phase enhancement can be observed through the ground-state probability after
the Ramsey sequence, which in general can be captured by:
\begin{equation}
P_{\mathrm{GS}}^{(N)}
=
C_N + \mathcal{A}_N \sin(N\delta T+\phi_N),
\label{eq:general_ramsey_equation}
\end{equation}
where $\mathcal{A}_N$, $C_N$, and $\phi_N$ are the oscillation amplitude,
offset, and phase offset, respectively.


To estimate the sensitivity we follow a Bayesian
analysis using an initial uniform prior.
For interacting Rydberg atoms, a fixed number of independent
measurements, $n_m$, is considered while we vary the system
size $N$. For non-interacting Rydberg atoms, each atom constitutes
an independent probe, and therefore the effective number of
measurements is $Nn_m$. The resulting posterior distribution
provides the uncertainty in the estimated ground-state
probability, $\sigma_P$.

This uncertainty is then converted into the uncertainty
in the free-evolution time $T$ through linear error propagation,
\begin{equation}
\sigma_{T_\star}
=
\frac{\sigma_P}
{\left|\partial P_{\mathrm{GS}}/\partial T\right|_{T=T_\star}},
\end{equation}
where $T_\star=T_\star(N)>0$ corresponds to the first maximum-slope
point of the Ramsey oscillations.
The uncertainty in the detuning is then obtained as
\begin{equation}
\sigma_\delta
=
\frac{\sigma_P}
{\left|\partial P_{\mathrm{GS}}/\partial\delta\right|_{T=T_\star}}
=
\frac{|\delta|}{T_\star}\sigma_{T_\star},
\label{eq:error_delta}
\end{equation}
where the estimated detuning
is evaluated at the maximum-slope point
$T_\star(N)$.

As we fix the $T_\star$ with the first maximum slope, we are therefore comparing configurations with different interrogation times. We introduce the reference time
$T_{\mathrm{ref}}=T_\star(N=1)$, corresponding to the
single-atom case. The corresponding reference-time normalized
sensitivity is
\begin{equation}
S_{\delta}(N)
=
\sigma_\delta(N)\frac{T_\star(N)}{T_{\mathrm{ref}}}
=
\frac{|\delta|}{T_{\mathrm{ref}}}\sigma_{T_\star}(N).
\label{eq.sens}
\end{equation}
This normalization removes the dependence on the
interrogation time at which each case is evaluated,
allowing us to compare the detuning resolution.

In the limit of a large number of independent measurements,
$n_m \gg 1$, the uncertainty on the population approaches the
quantum projection noise limit,
$\sigma_P \simeq \sqrt{\frac{P(1-P)}{n_m}}$.
For non-interacting ensembles, $n_m$ is replaced by the
effective number of measurements, $Nn_m$.

Considering the ideal Ramsey oscillation sequence with maximal contrast, the
normalized sensitivities become
\begin{equation}
\begin{aligned}
S_\delta^{(1)}
&=
\frac{1}{T_{\mathrm{ref}}\sqrt{n_m}},
\\[6pt]
S_\delta^{\mathrm{NI}}(N)
&=
\frac{1}{T_{\mathrm{ref}}\sqrt{Nn_m}},
\\[6pt]
S_\delta^{\mathrm{int}}(N)
&=
\frac{1}{T_{\mathrm{ref}}N\sqrt{n_m}}.
\end{aligned}
\label{eq.sensitivity_scaling}
\end{equation}
These three expressions illustrate the different scalings: the standard quantum limit,
$S_\delta^{\mathrm{NI}}\propto N^{-1/2}$, for independent
atoms and the ideal Heisenberg scaling,
$S_\delta^{\mathrm{int}}\propto N^{-1}$, for the
collective atom response. 
In the numerical analysis, deviations from these ideal
scalings are captured by the actual population uncertainties
and oscillation gradients. In particular, for a small number
of measurement runs, the Bayesian population uncertainty
exhibits a weaker dependence on $n_m$ than the asymptotic
$n_m^{-1/2}$ scaling, resulting in a smaller effective
scaling exponent. Such behavior is observed in Fig.~\ref{fig:sensitivity_non_interacting}(a), while comparing the non-interacting case for $n_m = 20$ and $n_{m} = 500$. For the interacting case displayed in the main text, the parameters have been optimized taking into account experimental lifetime limitations rather than maximizing the fidelity of the GHZ state, resulting in deviations from the ideal sensitivity scaling even for large $n_m$. To investigate the extent to which these deviations can be attributed to imperfect GHZ-state preparation, we consider a fixed interatomic separation of $R=8\,\mu$m, chosen to improve the preparation of the GHZ. Figure~\ref{fig:sensitivity_non_interacting}(b) compares the results obtained for the set of interatomic separations $\{R\}$ listed in Tab.~\ref{tab:timing_of_rabi_and_ramsey} with those obtained for the fixed separation. For $n_m=20$, the corresponding scaling exponents are $-0.89$ and $-0.99$, respectively, indicating that improving the GHZ-state preparation brings the sensitivity scaling closer to the Heisenberg limit.

\section{Errors in the \texorpdfstring{$\pi/2$}{pi/2}-pulse}
\label{sec.errors}

In this section, we explore how the Ramsey sequence is affected if the duration of the $\pi/2$-pulse does not coincide with the system being in an entangled state. To show the validity of our approach, we dramatise this by choosing a timing error purposely to not result in the GHZ state - see Fig.~\ref{fig:error}(a). Here the state populations are approximately, $P_{\mathrm{GS}} \approx 0.793$, $P_{\mathrm{FES}} \approx  0.206$ and $P_{\mathrm{OS}} \approx 0.001$ which is marked by $t_{\mathrm{pulse}}$ (the duration we take as the first and last pulse of the Ramsey sequence).
After the Ramsey sequence, the ground state is still recorded, which is shown in Fig.~\ref{fig:error}(b), for the black dots with a red fitted curve. 
Despite the mismatch between $t_{\mathrm{pulse}}$ and $T_{\pi/2}$ 
, the numerical results reveal that the Ramsey signal retains a sinusoidal dependence on $t_{\mathrm{pulse}}$, but with a reduced amplitude. This reduction arises because the pulse duration is not long enough to fully convert between the ground and fully excited state - so the amplitude of oscillation is not fully between zero and unity. These results are overlaid with a fit using Eq.~\eqref{eq:general_ramsey_equation}, meaning the protocol can still be used to estimate the applied detuning. Although, when calculating the sensitivity (using Eq.~\eqref{eq:error_delta} and Eq.~\eqref{eq.sens}) $S_{\delta}(N) \propto 1/\mathcal{A}_{N}$, so the reduced amplitude increases the sensitivity.

\end{document}